%% file: paper.tex
\documentclass{article} 
\usepackage{iclr2027_conference,times}
\iclrfinalcopy

\usepackage{hyperref}
\usepackage{url}

\usepackage{amsmath}
\usepackage[utf8]{inputenc} 
\usepackage[T1]{fontenc}    
\usepackage{hyperref}       
\usepackage{url}            
\usepackage{booktabs}       
\usepackage{amsfonts}       
\usepackage{nicefrac}       
\usepackage{microtype}      
\usepackage{xcolor}         
\usepackage{graphicx}
\usepackage{subcaption}     
\usepackage{algorithm}      
\usepackage{algpseudocode}  
\usepackage{amsthm}         
\newtheorem{definition}{Definition}

\title{Share First, Specialize Later: Temporal Parameter Sharing in Multi-Agent Reinforcement Learning}

\author{%
  \textbf{Wen Xing}$^{1}$ \quad \textbf{Shuai Li}$^{2}$ \quad \textbf{Ebasa Temesgen}$^{1}$ \quad \textbf{Mingyi Hong}$^{1}$ \quad \textbf{Maria Gini}$^{1}$ \\[4pt]
  $^{1}$University of Minnesota -- Twin Cities \quad $^{2}$Palo Alto Networks \\
  \texttt{\{xingx023,temes021,mhong,gini\}@umn.edu} \quad \texttt{sli1@paloaltonetworks.com}
}

\newcommand{\rev}[1]{{\color{black}#1}}

\newcommand{\thetahom}{\boldsymbol{\theta}_{\mathrm{HOM}}}
\newcommand{\thetahet}{\boldsymbol{\theta}_{\mathrm{HET}}}
\newcommand{\Thetahom}{\Theta_{\mathrm{HOM}}}

\begin{document}

\maketitle

\input{abstract}

\input{introduction}
\input{background}
\input{related_work}
\input{our_work}
\input{bayesian_optim}
\input{experiment}
\input{conclusion}

\input{ai_use_statement}

\bibliographystyle{unsrtnat}
\bibliography{mybib}

\clearpage
\appendix
\input{appendix}

\end{document}

%% file: abstract.tex
\begin{abstract}
In multi-agent reinforcement learning (MARL) behavioral diversity among
agents is crucial when a task requires them to pursue distinct goals,
cover different areas, or take on asymmetric roles. Existing methods
induce this diversity by modifying the training objective or the policy
architecture, often at the cost of extra structural and hyperparameter
complexity. We instead induce diversity through training dynamics alone,
via \emph{temporal parameter sharing}: agents first pre-train a single
shared, homogeneous policy, then split into independently trained,
heterogeneous policies initialized from it. We formalize the choice of how
long to pre-train homogeneously as a bilevel optimization problem.
Since its non-convex lower level cannot be differentiated through, we solve it
with Bayesian optimization over the switch point — an approach we call
\textbf{BOSS} (Bayesian Optimization for Shared-to-Split training). Across
three multi-agent tasks (dispersion, navigation, and predator-prey)
with two MARL algorithms (IPPO and MADDPG), BOSS
matches or even exceeds DiCo, a state-of-the-art diversity-control baseline
evaluated at its own best published configuration without any change to the policy architecture. 
The variation in the switch point found by BOSS tracks how symmetric each
task's underlying coordination problem is, positioning the duration of
homogeneous pre-training as an interpretable, previously underappreciated
diagnostic of task structure rather than a hyperparameter to tune away.
\end{abstract}

%% file: introduction.tex
\section{Introduction}
Multi-agent reinforcement learning (MARL) studies decision-making problems in which multiple agents learn and act in a shared environment. Training MARL policies is a non-convex optimization problem, and a central challenge is balancing coordination (homogeneity) against specialization (heterogeneity). A common way to exploit homogeneity is parameter sharing, in which all agents use a single policy network~\citep{gupta2017cooperative,terry2020revisiting}: it improves sample efficiency but biases agents toward identical behavior, limiting specialization~\citep{christianos2021scaling}.

Existing approaches encourage diversity through intrinsic rewards~\citep{jaques2019social,jiang2021emergence,li2021celebrating}, auxiliary losses~\citep{mahajan2019maven,wang2020roma}, or explicit agent policy decomposition~\citep{bettini2024controlling,fuhps,qin2025gradps,tessera2026hypermarl}. Although effective, these methods resolve the homogeneity--heterogeneity trade-off statically: it is fixed in the architecture or the objective and held constant throughout training.

\begin{figure}[t]
    \centering
    \includegraphics[width=\linewidth]{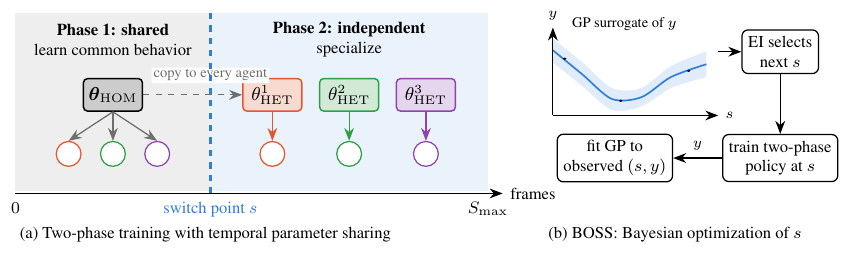}
    \caption{Overview of BOSS. (a) Temporal parameter sharing: all agents share one policy $\thetahom$ for the first $s$ frames; then each agent is initialized from it and trained independently for the remaining $S_{\max} - s$ frames. (b) Bayesian optimization over the switch point: each training run at $s$ yields an observed objective $y$ (the negative final return; Section~\ref{sec:bo}), and a GP surrogate of $y$ guides Expected Improvement to the next $s$ to evaluate.}
    \label{fig:overview}
\end{figure}

In this work, we take a different perspective: we treat the trade-off as a \emph{temporal} choice. The question is not \emph{whether} agents should share parameters, but \emph{for how long}. We instantiate this view as \textbf{temporal parameter sharing}, a two-phase framework of homogeneous pre-training followed by heterogeneous fine-tuning. In the first phase, agents share policy parameters to learn common behaviors; in the second, each agent is initialized from the shared policy and trained independently to develop specialized strategies. We formalize this process as a bilevel optimization problem, in which the shared parameters $\thetahom$ learned in the first phase are the upper-level variable: they determine the initialization, and hence the final solution quality, of the lower-level heterogeneous (non-convex) problem. Standard gradient-based bilevel methods~\citep{colson2007overview,sinha2018review} are ill-suited here. The lower level is solved by thousands of stochastic policy-gradient updates on a non-convex objective, so it neither reaches a stationary point suitable for implicit differentiation nor admits tractable differentiation through its unrolled updates. We therefore parameterize the upper level by a single scalar: the \emph{switch point} $s$, i.e., the number of training frames spent in pre-training before switching to independent fine-tuning. We treat the choice of $s$ as a black-box optimization problem and solve it with Bayesian optimization (BO) using a Gaussian-process surrogate. We call the resulting method \textbf{BOSS} (Bayesian Optimization for Shared-to-Split training; Figure~\ref{fig:overview}).

We compare BOSS against DiCo~\citep{bettini2024controlling} on three multi-agent tasks (dispersion, navigation, and predator-prey), asking how many frames of shared, homogeneous learning each task needs before independent, heterogeneous learning should take over. We find that this balance is decisive: it is not a minor tuning knob, but the difference between matching a state-of-the-art diversity-control baseline and \rev{reaching clearly lower reward than it}.

With a well-chosen switch point, BOSS matches or \rev{improves on} DiCo, which relies on a dedicated policy architecture, on every task, without any architectural change of our own. Shared pre-training is thus an effective training mechanism in its own right. We further find that the optimal switch point is strongly task-dependent. When agents pursue individually distinct goals from the outset (navigation), switching almost immediately is best (0.5\% of the training budget). When agents must break symmetry over shared targets (dispersion), a longer shared phase pays off (21\% of the budget). The switch point is therefore not merely a hyperparameter to tune away: it is an interpretable diagnostic of how much of a task's optimal behavior is shared across agents.

We summarize our contributions as follows:
\begin{itemize}

    \item \textbf{Reframing the homogeneity--heterogeneity trade-off as a temporal choice.} Unlike existing approaches, which fix the trade-off in the learning objective (auxiliary diversity losses, intrinsic rewards) or the policy architecture (explicit shared/individual parameter decompositions), we treat \emph{how long} agents train with shared parameters before specializing as the quantity to optimize.

    \item \textbf{A bilevel-optimization formulation of the shared/independent training balance.} We formalize two-phase training as a bilevel optimization problem (Definition~\ref{def:bilevel}): the upper level selects the shared pre-trained parameters, which initialize the lower-level, non-convex training of independent heterogeneous policies. We show why standard gradient-based bilevel methods are ill-suited to this setting and parameterize the upper level by a single scalar, the switch point $s$, which motivates a black-box treatment.

    \item \textbf{Bayesian optimization as a practical solver.} We treat switch-point selection as black-box optimization over $s \in [0, S_{\max}]$ and solve it with a Gaussian-process surrogate and Expected Improvement (Section~\ref{sec:bo}), locating a strong switch point per task within a budget of eight training runs.

    \item \textbf{Empirical evidence that the switch point matters and is interpretable.} Across three multi-agent tasks, BOSS matches or \rev{improves on} DiCo~\citep{bettini2024controlling} without any architectural change. The optimal switch point varies widely across tasks, from almost immediate splitting in navigation (0.5\% of the budget) to a substantial shared phase in dispersion (21\%), and reflects how much of each task's optimal behavior is shared across agents.

\end{itemize}

The paper is organized as follows. Section~\ref{sec:background} introduces background on reinforcement learning and multi-agent reinforcement learning. Section~\ref{sec:related-work} reviews related work on behavior diversity in MARL. Section~\ref{sec:our-work} formalizes our two-phase training scheme as a bilevel optimization problem and presents our Bayesian optimization solution. Section~\ref{sec:experiments} reports our empirical study, \rev{Section~\ref{sec:limitations} discusses limitations and future work,} and Section~\ref{sec:conclusion} concludes.

%% file: background.tex
\section{Background}
\label{sec:background}
\subsection{Reinforcement Learning}
In reinforcement learning (RL), an agent learns by trial and error to act so as to maximize its cumulative reward. Its behavior is given by a policy $\pi_\theta$, typically a neural network with parameters $\theta$, and learning solves the non-convex problem
\begin{equation}
    \max_{\theta} \quad \mathbb{E}_{\tau \sim \pi_\theta} \left[ \sum_{t=0}^{H} R(s_t, a_t) \right],
\end{equation}
where $\tau$ is a trajectory sampled by running $\pi_\theta$, $s_t$ and $a_t$ are the state and action at time step $t$, $H$ is the episode horizon, and $R$ is the reward function. (In practice, returns are estimated with a discount factor $\gamma \in (0, 1]$.) Policy-gradient methods~\citep{williams1992simple} solve this problem by stochastic gradient ascent on sampled trajectories. Proximal Policy Optimization (PPO)~\citep{schulman2017ppo}, the most widely used of these, maximizes a clipped surrogate objective that limits how far each update can move the policy, together with a learned critic that estimates advantages.

\subsection{Multi-Agent Reinforcement Learning}
\label{sec:marl}
In multi-agent reinforcement learning (MARL), multiple agents learn in a shared environment; because the other agents' policies change as they learn, each agent faces a non-stationary environment. We model the problem as a Partially Observable Markov Game (POMG)~\citep{littman1994markov} $\langle \mathcal{N}, \mathcal{S}, \{\mathcal{O}_i\}_{i \in \mathcal{N}}, \{\mathcal{A}_i\}_{i \in \mathcal{N}}, \{\mathcal{R}_i\}_{i \in \mathcal{N}}, \mathcal{T}, \gamma \rangle$, where $\mathcal{N}=\{1,\ldots,n\}$ is the set of agents, $\mathcal{S}$ the global state space, $\mathcal{O}_i$, $\mathcal{A}_i$ and $\mathcal{R}_i$ agent $i$'s observation space, action space and reward function, $\mathcal{T}$ the stochastic transition model over the joint action $\mathbf{a}_t = (a^1_t, \ldots, a^n_t)$, and $\gamma$ the discount factor. Each agent $i$ acts according to a policy $\pi_i(a_i \mid o_i)$ with parameters $\theta_i \in \Theta$, where $\Theta$ is the parameter space of a single agent's policy network, common to all agents because they share the same architecture. In the adversary group of predator-prey (Section~\ref{sec:experiments}), all agents in the group receive the same reward, $\mathcal{R}_i = \mathcal{R}$, which we write as $R(s_t, \mathbf{a}_t)$; in navigation and dispersion, each agent receives its own reward $\mathcal{R}_i(s_t, \mathbf{a}_t)$.

Because every agent's policy lives in the same space $\Theta$, agents can be trained either with a single set of shared parameters ($\theta_1 = \cdots = \theta_n$) or with independent, per-agent parameters~\citep{gupta2017cooperative,terry2020revisiting,christianos2021scaling}. Sharing improves sample efficiency, since experience from any agent updates the same weights, but biases all agents toward the same behavior; independent parameters let agents specialize, at the cost of that efficiency. This tension is the central design axis of this paper: Section~\ref{sec:our-work} formalizes it as a bilevel optimization problem over \emph{when}, rather than \emph{whether}, agents share parameters.

Following DiCo~\citep{bettini2024controlling}, which chose each task's algorithm according to the task's needs (e.g., reward sparsity), we use IPPO~\citep{dewitt2020independent} for navigation and predator-prey, and MADDPG~\citep{lowe2017maddpg} for dispersion. IPPO applies PPO to each agent independently, with stochastic policies. MADDPG extends DDPG~\citep{lillicrap2016ddpg}, an off-policy actor-critic method with deterministic policies, to multiple agents by training each agent's critic centrally on all agents' observations and actions. Whether agents share parameters is orthogonal to the choice of algorithm. This setup keeps the comparison with DiCo like-for-like and spans on-policy and off-policy algorithms as well as individual and shared rewards, so our findings are not an artifact of any one algorithm or reward design.

%% file: related_work.tex
\section{Related Work: Behavior Diversity in MARL}
\label{sec:related-work}
Many multi-agent tasks require agents to behave differently in order to cooperate effectively and maximize the team reward. Parameter sharing can produce some behavioral variation by conditioning a shared policy on agent-specific inputs such as agent IDs~\citep{terry2020revisiting}, but a single shared network still biases agents toward similar behavior, and selectively sharing parameters among groups of agents can improve on full sharing~\citep{christianos2021scaling}. The methods below promote diversity by changing either the learning objective or the policy architecture.

\paragraph{Diversity through the objective.}
One line of work adds intrinsic rewards for diverse behavior, such as rewards for social influence between agents' actions~\citep{jaques2019social} or for how identifiable an agent is from its observations~\citep{jiang2021emergence}. \citet{li2021celebrating} combine shared and agent-specific network components with a mutual-information objective between an agent's identity and its trajectory. Another line adds auxiliary losses: MAVEN~\citep{mahajan2019maven} maximizes mutual information between trajectories and a latent variable, and ROMA~\citep{wang2020roma} regularizes agents toward learning specialized roles. Because these diversity terms are added to the task objective, they can conflict with it and typically require task-specific tuning of their weights.

\paragraph{Diversity through the architecture.}
DiCo~\citep{bettini2024controlling}, our main baseline, represents each agent's policy as the sum of a shared (homogeneous) component $\pi_h$ and an agent-specific (heterogeneous) deviation $\pi_{h,i}$, rescaled to a desired level of diversity:
\begin{equation}
\pi_i(o) = \pi_h(o) + \frac{\text{SND}_{\text{des}}}{\widehat{\text{SND}}}\,\pi_{h,i}(o),
\end{equation}
where $\widehat{\text{SND}}$ is the measured System Neural Diversity of the deviations $\{\pi_{h,i}\}_{i \in \mathcal{N}}$ (the average pairwise Wasserstein distance between agents' action distributions) and $\text{SND}_{\text{des}}$ is the target. DiCo thus controls diversity exactly without modifying the learning objective, but requires choosing $\text{SND}_{\text{des}}$ for each task. GradPS~\citep{qin2025gradps} instead addresses gradient conflict: it identifies neurons whose updates are largely cancelled by conflicting gradients across agents and clones them, assigning each clone to a group of agents with low mutual conflict, so that diversity arises as a by-product of resolving conflict. HyperMARL~\citep{tessera2026hypermarl} keeps full sharing but generates agent-specific actor and critic weights with an agent-conditioned hypernetwork, which decouples observation- and agent-conditioned gradients; homogeneous, heterogeneous, or mixed behaviors can emerge, but the level of diversity cannot be specified directly. HPS~\citep{fuhps} observes that agents' gradients tend to agree in direction but conflict in scale; it constrains a shared backbone to the unit hypersphere and restores heterogeneous response magnitudes with agent-specific scale-and-shift factors.

\paragraph{Positioning of our work.}
All of the methods above fix the homogeneity--heterogeneity trade-off in the objective or the architecture, and keep that choice constant throughout training. We leave the objective and the architecture unchanged and instead vary \emph{when} agents stop sharing parameters: agents train with full sharing up to a switch point and independently afterwards. Choosing this switch point is a problem of optimizing a training schedule, which relates our approach to hyperparameter optimization for deep learning, including Bayesian optimization~\citep{snoek2012practical} and population-based training~\citep{jaderberg2017pbt}, which adapts hyperparameters during training. We use Bayesian optimization because each evaluation is a full, expensive MARL training run and the search space is a single scalar (Section~\ref{sec:bo}).

%% file: our_work.tex
\section{Temporal Parameter Sharing as Bilevel Optimization}
\label{sec:our-work}

DiCo~\citep{bettini2024controlling} combines homogeneity and heterogeneity \emph{architecturally}, splitting each agent's policy into a shared component and an agent-specific one. We combine them \emph{temporally} instead: the policy architecture is left unchanged, and agents first share parameters and then train independently. This section formalizes this two-phase scheme as a bilevel optimization problem; Section~\ref{sec:bo} presents the Bayesian optimization search that solves it.

\subsection{Two-Phase Training via Temporal Parameter Sharing}

We divide training into two phases. In the first \emph{homogeneous} phase, all agents share a single set of policy parameters and jointly learn common behavior; we denote the resulting shared parameters $\thetahom$. In the second \emph{heterogeneous} phase, each agent's policy is initialized from $\thetahom$ and then trained independently, allowing agent-specific behavior to emerge; we denote the resulting per-agent parameters $\thetahet^*$. Because heterogeneous training begins from $\thetahom$, the quality of $\thetahet^*$ is shaped by the outcome of the homogeneous phase. We formalize this dependency as a bilevel optimization problem.

\textbf{Setup.} As in Section~\ref{sec:background}, let $\mathcal{N} = \{1, \ldots, n\}$ index the agents, $\Theta$ the parameter space of a single agent's policy, $H$ the episode horizon, and $\mathcal{R}_i$ agent $i$'s reward. A joint parameter vector $\boldsymbol{\theta} = (\theta^1, \ldots, \theta^n) \in \Theta^n$ induces the joint policy $\boldsymbol{\pi}_{\boldsymbol{\theta}} = (\pi_{\theta^1}, \ldots, \pi_{\theta^n})$, and $S_{\max}$ denotes the total training budget in environment frames. The quantity we ultimately care about is the average return of the agents,
\begin{equation}
\label{eq:def-LU}
    L_U(\boldsymbol{\theta}) := -\,\mathbb{E}_{\tau \sim \boldsymbol{\pi}_{\boldsymbol{\theta}}} \left[ \frac{1}{n} \sum_{i \in \mathcal{N}} \sum_{t=0}^{H} \mathcal{R}_i(s_t, \mathbf{a}_t) \right], \qquad L_U : \Theta^n \to \mathbb{R},
\end{equation}
which reduces to the shared return $R(s_t, \mathbf{a}_t)$ when all agents share a reward. During training, each agent $i$ minimizes its own training loss $\ell_i(\theta^i; \boldsymbol{\theta}^{-i})$, given by whichever RL algorithm the task uses (the PPO clipped surrogate for IPPO, or a deterministic policy-gradient loss for MADDPG); $\ell_i$ depends on the other agents' parameters $\boldsymbol{\theta}^{-i}$ through the environment and, for MADDPG, the centralized critic. Nothing in this section depends on the particular choice of $\ell_i$.

We describe the two phases as training operators. Let $\Thetahom := \{\boldsymbol{\theta} \in \Theta^n : \theta^1 = \cdots = \theta^n\} \cong \Theta$ be the set of fully shared parameter assignments. The \emph{shared-training operator} $\mathcal{A}_{\mathrm{sh}}(\boldsymbol{\theta}_0; s) \in \Thetahom$ runs the task's RL algorithm for $s$ frames from a random initialization $\boldsymbol{\theta}_0 \in \Thetahom$ with parameters tied across agents, so that every update keeps the parameters in $\Thetahom$. The \emph{independent-training operator} $\mathcal{A}_{\mathrm{ind}}(\boldsymbol{\theta}; B) \in \Theta^n$ starts every agent at its component of $\boldsymbol{\theta}$ and runs $B$ frames of per-agent updates,
\begin{equation}
    \theta^i_{\mathrm{HET}} \;\leftarrow\; \operatorname{RL\text{-}update}\big(\theta^i_{\mathrm{HET}};\; \ell_i(\theta^i_{\mathrm{HET}}; \thetahet^{-i})\big), \qquad \forall i \in \mathcal{N},
\end{equation}
with parameters untied across agents, so that agents are free to diverge.

\begin{definition}[Two-Phase Bilevel Training Problem]
\label{def:bilevel}
Given a lower-level budget $B$, the \emph{two-phase bilevel training problem} is
\begin{align}
    &\min_{\thetahom \,\in\, \Thetahom} \; L_U\big(\thetahet^*(\thetahom)\big) \label{eq:upper-level-formal} \\
    &\text{s.t.} \quad \thetahet^*(\thetahom) \;=\; \mathcal{A}_{\mathrm{ind}}(\thetahom; B). \label{eq:lower-level-formal}
\end{align}
The upper-level variable $\thetahom$ is restricted to the shared set $\Thetahom$, while the lower-level solution $\thetahet^*$ is initialized at $\thetahom$ but is free to leave $\Thetahom$.
\end{definition}

Following bilevel formulations of meta-learning~\citep{finn2017maml,rajeswaran2019imaml}, we define the lower-level solution as the \emph{output of a training procedure}, not as an exact minimizer $\arg\min_{\thetahet} \sum_i \ell_i$. This distinction matters here. The lower-level objective does not depend on $\thetahom$ at all, so its set of exact minimizers would be the same for every upper-level choice. $\thetahom$ influences the outcome only by determining where non-convex training starts, and hence which solution it reaches. Solving Equation~\ref{eq:upper-level-formal} therefore amounts to finding the initialization from which independent training reaches a good solution.

\textbf{Why gradient-based bilevel methods do not apply.} The dominant solution methods for bilevel optimization are gradient-based~\citep{colson2007overview,sinha2018review}: they differentiate the upper-level objective through the lower-level solution, either by unrolling the lower-level optimization or by applying the implicit function theorem at a lower-level stationary point. Neither route is practical here. The lower level consists of thousands of stochastic policy-gradient updates on a non-convex, non-smooth objective (PPO's clipped surrogate under stochastic environment sampling), so it does not settle at a stationary point suitable for implicit differentiation, and its trajectory is far too long to differentiate through.

\textbf{Reducing the search to the switch point.} Searching over $\Thetahom$ directly is also infeasible: it is the full, high-dimensional space of network parameters, and each evaluation of Equation~\ref{eq:upper-level-formal} costs a full training run. We therefore restrict the upper level to the candidates that shared training actually produces, $\thetahom(s) := \mathcal{A}_{\mathrm{sh}}(\boldsymbol{\theta}_0; s)$ for $s \in [0, S_{\max}]$, and give the lower level the remaining budget $B = S_{\max} - s$, so that every candidate uses the same total budget. The upper-level search then collapses to a single scalar, the \emph{switch point} $s$. Section~\ref{sec:bo} searches over $s$ with Bayesian optimization, and Algorithm~\ref{alg:bo} in Appendix~\ref{sec:appendix-alg} gives the full two-phase training procedure for a given $s$.

%% file: bayesian_optim.tex
%

\subsection{Solving the Bilevel Problem via Bayesian Optimization}
\label{sec:bo}

Because gradient-based bilevel methods do not apply (Section~\ref{sec:our-work}), we treat the search over switch points as black-box optimization and solve it with Bayesian optimization (BO)~\citep{snoek2012practical}. BO only queries the \emph{outcome} of a full two-phase training run, treating everything inside the run as an opaque function evaluation, so it never needs to differentiate through the lower level. Combined with the two-phase training scheme of Section~\ref{sec:our-work}, this search completes BOSS.

\textbf{The switch-point objective.} With the upper level restricted to the shared checkpoints $\thetahom(s)$ and the lower-level budget set to $B = S_{\max} - s$ (Section~\ref{sec:our-work}), Equation~\ref{eq:upper-level-formal} becomes
\begin{equation}
\label{eq:switch-objective}
    \min_{s \,\in\, [0,\, S_{\max}]} \; f(s), \qquad
    f(s) \;:=\; L_U\!\left(\mathcal{A}_{\mathrm{ind}}\big(\thetahom(s);\, S_{\max} - s\big)\right),
\end{equation}
where each evaluation of $f$ costs one full two-phase training run.

\textbf{Gaussian process surrogate.} BO maintains a probabilistic surrogate of $f$; we use a Gaussian process (GP)~\citep{rasmussen2006gaussian},
\begin{equation}
\label{eq:gp-prior}
    f(s) \;\sim\; \mathcal{GP}\big(\mu(s),\, k(s, s')\big),
\end{equation}
with mean function $\mu$ and covariance kernel $k$, and update its posterior after each new observation. Because each observation comes from a single training seed, we model observations as noisy, $y_i = f(s_i) + \epsilon_i$ with $\epsilon_i \sim \mathcal{N}(0, \sigma_n^2)$.

\textbf{Acquisition function.} Given the current posterior, an acquisition function scores each candidate switch point by how worthwhile it is to evaluate next, trading off exploitation of points the model believes are good against exploration of points it is uncertain about. We use Expected Improvement (EI)~\citep{jones1998efficient},
\begin{equation}
\label{eq:ei}
    \mathrm{EI}(s) \;=\; \mathbb{E}\big[\max(f_{\text{best}} - f(s),\, 0)\big],
\end{equation}
where $f_{\text{best}}$ is the best (lowest) value observed so far, and query next the switch point
\begin{equation}
\label{eq:ei-argmax}
    s_{n+1} \;=\; \arg\max_{s \,\in\, [0,\, S_{\max}]} \; \mathrm{EI}(s).
\end{equation}

\textbf{Procedure.} Figure~\ref{fig:overview}(b) illustrates the search, and Algorithm~\ref{alg:bo} in Appendix~\ref{sec:appendix-alg} gives it in full. The inner subroutine \textsc{TwoPhaseTrain} evaluates $f$ at one switch point by running shared training for $s$ frames and independent training for the remaining $S_{\max} - s$ frames. The outer loop starts from a small random initial design and then queries the EI maximizer until a fixed budget of training runs is spent; in our experiments we use three random initial points followed by five EI-guided queries, i.e., eight training runs per task (Section~\ref{sec:experiments}). Because the shared phase does not depend on $s$ beyond its length, shared-phase checkpoints can be cached and reused across queries: a query at $s$ can resume from any cached checkpoint at $s' \leq s$, which reduces the cost of each evaluation.

\textbf{Stopping.} We use a fixed budget of training runs because each evaluation of $f$ is expensive and the budget can be matched to available compute. An adaptive alternative is to stop once $\max_s \mathrm{EI}(s)$ falls below a small threshold, indicating that no untried switch point is likely to improve meaningfully on the current best.

%% file: experiment.tex
%

\section{Experiments}
\label{sec:experiments}

We evaluate BOSS on three tasks from the VMAS simulator~\citep{bettini2022vmas}: dispersion, navigation, and predator-prey (Appendix~\ref{sec:appendix-tasks}). Training uses TorchRL~\citep{bou2023torchrl} and BenchMARL~\citep{bettini2024benchmarl}. We compare against DiCo~\citep{bettini2024controlling} at each task's best published diversity target (\texttt{desired\_snd}), and where available, against two naive controls: full parameter sharing (FuPS), where all agents share one policy for the whole budget, and no parameter sharing (NoPS), where agents train independently from the start. On each task, BOSS searches for the switch point with eight single-seed training runs (three random, five EI-guided; Section~\ref{sec:bo}); we then re-evaluate the best switch point found, together with DiCo, over \rev{10 seeds, excluding from the BOSS runs the seed used in the search}. We report the per-agent, per-step reward at the end of training; the search minimizes its negative, $y$. Sections~\ref{sec:exp-dispersion} and~\ref{sec:exp-navigation} present dispersion and navigation in detail, and Section~\ref{sec:exp-synthesis} summarizes all three tasks, with predator-prey detailed in Appendix~\ref{sec:exp-tag}.

\subsection{Dispersion: A Balanced Middle Ground}
\label{sec:exp-dispersion}

In Dispersion, $n=4$ agents start at the center of a 2D workspace and $n$ food particles are placed at random. Each agent receives a reward of 1 for each particle it eats (rewards are individual, not shared) and observes its relative position to every particle and whether each has been eaten. An ideal team disperses so that each agent pursues a different particle. We train with MADDPG, with DiCo at \texttt{desired\_snd=6}.

\input{figure_dispersion_bo}

\begin{figure}[t]
    \centering
    \includegraphics[width=0.7\linewidth]{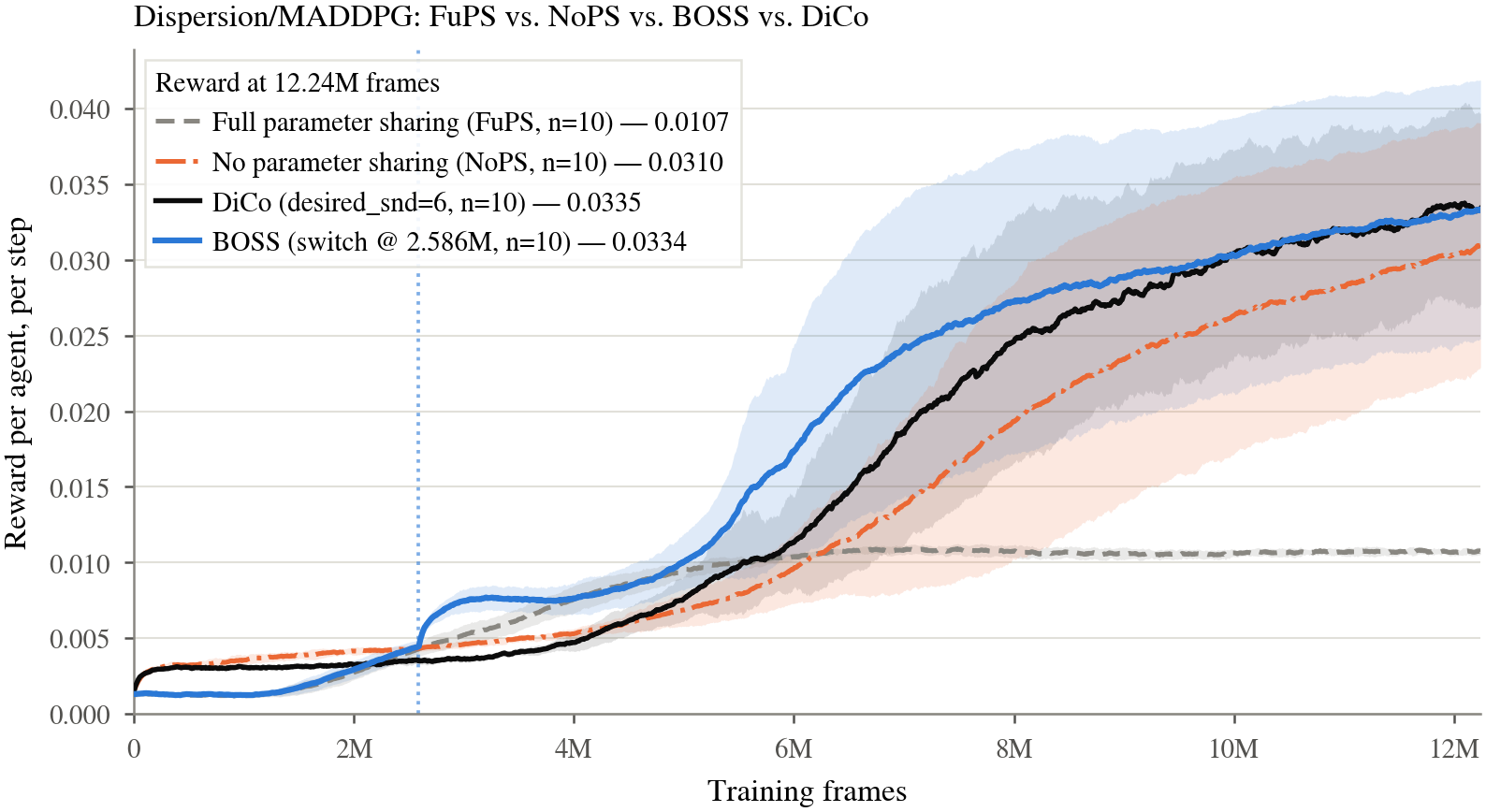}
    \caption{\rev{Dispersion (MADDPG): per-agent, per-step reward vs.\ training
    frames over a 12{,}240{,}000-frame budget for FuPS (dashed gray, final
    0.0107), NoPS (dash-dot orange, final 0.0310), DiCo
    (\texttt{desired\_snd=6}, solid black, final 0.0335), and BOSS (solid blue,
    switch at 2{,}586{,}000 frames, marked by the dotted vertical line, final
    0.0334). All methods are averaged over 10 training seeds, with shaded
    bands showing $\pm 1$ std. All curves are EMA-smoothed ($\alpha=0.9$) for
    readability.}}
    \label{fig:dispersion-bo-results}
\end{figure}

\rev{In Figure~\ref{fig:dispersion-bo-results}, we compare the four methods over 10 training seeds each.} Sharing for the whole budget \rev{reaches the lowest reward} (0.0107): a single policy \rev{has difficulty breaking} the symmetry needed for agents to spread across distinct targets. Sharing nothing reaches \rev{0.0310}, still short of DiCo. The search places the best switch point in the middle of the range, at 2.586M frames (21.1\% of the budget); switching before 10\% or after two-thirds of the budget scores far lower. The search is also efficient: after only four evaluations, the GP's Expected Improvement already peaked close to the point BOSS queried next, which turned out to be the best overall (Figure~\ref{fig:dispersion_bo_gp}). \rev{Over these seeds, BOSS reaches 0.0334 at the end of training, on par with DiCo (0.0335) and above NoPS (0.0310) by 8\% and FuPS by about $3\times$. BOSS jumps right after the switch and learns faster than DiCo and NoPS from about 4M to 10M frames, after which DiCo closes the gap; the seed bands of the three methods overlap late in training. BOSS's faster learning matters when the training budget is limited, as it often is in practice: for any budget between about 4M and 10M frames, BOSS reaches a higher mean reward than DiCo.} Dispersion thus needs a substantial shared phase of about one-fifth of the budget: both too little and too much sharing leave much performance on the table.

\subsection{Navigation: Splitting Almost Immediately}
\label{sec:exp-navigation}

\begin{figure}[t]
    \centering
    \includegraphics[width=0.7\linewidth]{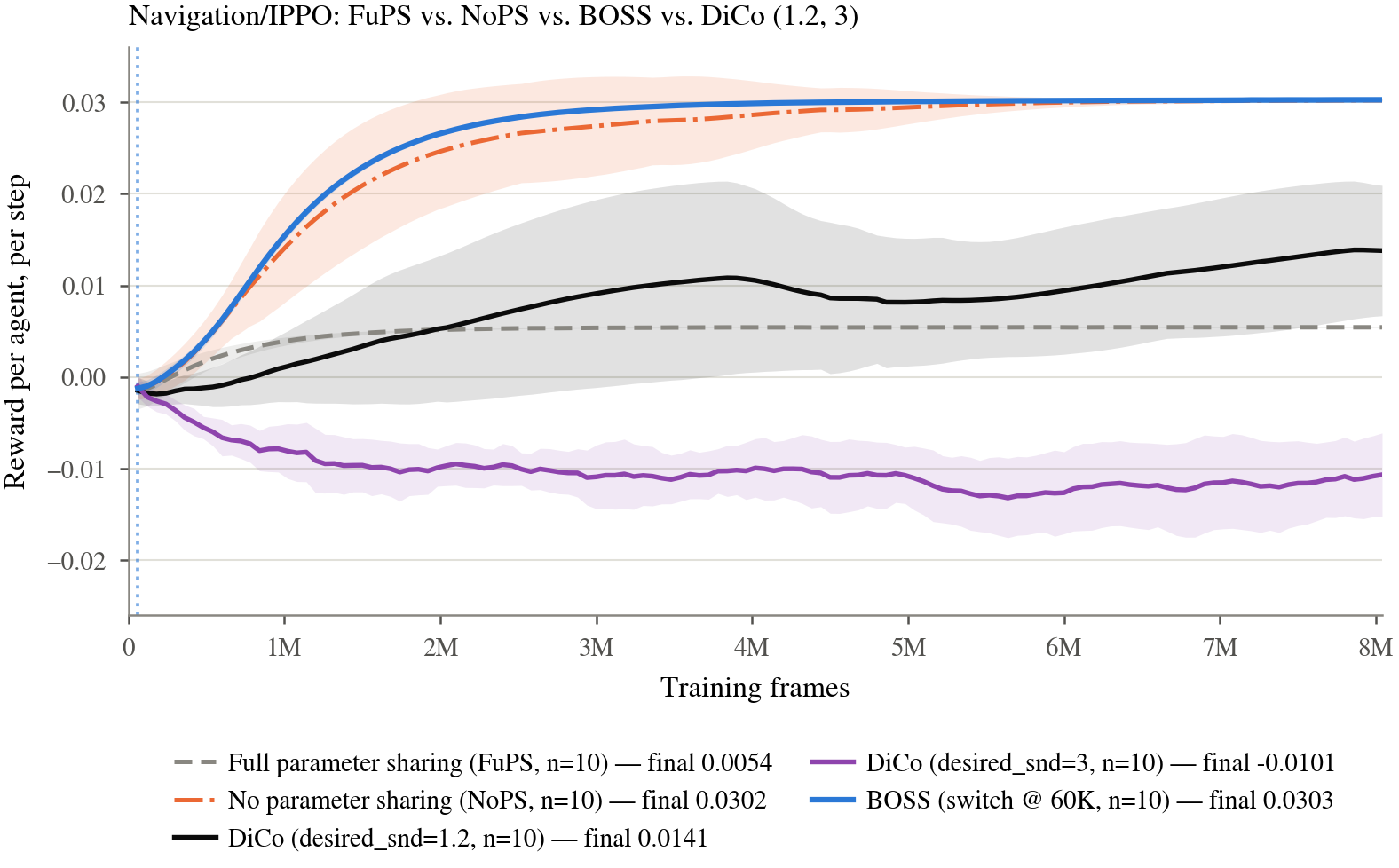}
    \caption{\rev{Navigation (IPPO): per-agent, per-step reward vs.\ training
    frames over an 8{,}000{,}000-frame budget for FuPS (dashed gray, final
    0.0054), NoPS (dash-dot orange, final 0.0302), DiCo
    (\texttt{desired\_snd=1.2}, solid black, final 0.0141), DiCo
    (\texttt{desired\_snd=3}, solid purple, final $-$0.0101), and BOSS (solid
    blue, switch at 60{,}000 frames, final 0.0303; the switch is marked by the
    dotted vertical line). All methods are averaged over 10 training seeds,
    with shaded bands showing $\pm 1$ std. All curves are EMA-smoothed
    ($\alpha=0.9$) for readability.}}
    \label{fig:navigation-bo-results}
\end{figure}

In Navigation, two agents are each assigned their own goal and receive individual rewards for progress toward and reaching it; each observes its own position and velocity and the relative positions of all agents and goals. We train with IPPO and run DiCo with two target SNDs, \rev{\texttt{desired\_snd=1.2} and \texttt{desired\_snd=3}}. The search runs over a 12{,}000{,}000-frame budget (Table~\ref{tab:navigation_bo} in Appendix~\ref{sec:appendix-discussion}); the four regimes are then compared over 8{,}000{,}000 frames (Figure~\ref{fig:navigation-bo-results}).

\rev{In Figure~\ref{fig:navigation-bo-results}, we compare the four methods over 10 training seeds each. BOSS and NoPS reach nearly the same final reward (0.0303 vs.\ 0.0302), about twice that of DiCo at \texttt{desired\_snd=1.2} (0.0141) and more than $5\times$ that of FuPS (0.0054). FuPS stays low because a single shared policy cannot specialize to distinct per-agent goals, and a larger target SND does not help DiCo: at \texttt{desired\_snd=3} its reward is negative ($-$0.0101). The BO search for BOSS is unambiguous (Table~\ref{tab:navigation_bo}): every switch point at or below 4\% of the budget reaches 0.030--0.0305, while every point at 10\% or more drops to 0.007--0.022. The best point shares for only 0.5\% of the budget (60{,}000 frames), yet this brief shared phase brings clear benefits over NoPS: BOSS learns slightly faster and varies much less across seeds, especially early in training. Its seed bands are as thin as those of FuPS, BOSS thus combines the high final reward of NoPS with the stability of FuPS. Unlike in dispersion, agents here share little behavior, so a very short shared phase suffices: it gives both agents basic goal-directed movement before they specialize, improving the speed and reliability of learning.}

\subsection{Cross-Task Summary}
\label{sec:exp-synthesis}

\rev{Table~\ref{tab:cross-task-summary} summarizes the three tasks along three criteria: final reward, learning speed, and stability across seeds. On final reward, BOSS matches or exceeds DiCo at its best published setting on every task, from a tie on dispersion to $+$115\% on navigation and $+$72\% on predator-prey, without any architectural change. On learning speed, BOSS reaches both 50\% and 75\% of the best final reward sooner than DiCo and NoPS on dispersion and predator-prey, and on predator-prey DiCo and NoPS do not reach 75\% on average within the budget. BOSS also has the largest area under the mean learning curve on all three tasks. On navigation, BOSS and NoPS both reach 50\% in about 1M frames, and BOSS reaches 75\% earlier (1.5M vs.\ 1.7M frames). On dispersion, the gap to DiCo (6.0M vs.\ 6.8M frames at 50\%) is small relative to the variation across seeds. On stability, BOSS varies far less across seeds than DiCo on navigation and predator-prey, and less than NoPS and FuPS at the end of training on predator-prey; on navigation it matches NoPS at the end but varies much less early in training. On dispersion, BOSS varies as much as NoPS and more than DiCo. In predator-prey (Appendix~\ref{sec:exp-tag}), two predators chase a single prey, which is frozen after 3M frames for all methods; the searched switch point (86.5\% of the budget) reaches 1.0986 over 10 seeds, 10\% above full sharing (0.9949), so on this task a long shared phase followed by a late split is best.}

\begin{table}[t]
\centering
\caption{Cross-task summary of the best switch point found by Bayesian
optimization, as a fraction of that task's total frame budget, and its
improvement over the DiCo baseline. \rev{BOSS and DiCo values are means over 10 seeds. \textbf{Speed} is the number of frames (in millions) at which the seed-averaged learning curve first reaches 50\% or 75\% of the best final reward on the task, for BOSS / DiCo / NoPS / FuPS; ``never'' means the seed-averaged curve does not reach it within the budget. \textbf{Stability} is the coefficient of variation (CV, the standard deviation divided by the mean) of the final reward across seeds, for BOSS / DiCo / NoPS / FuPS (lower is more stable); the low CV of FuPS on navigation and dispersion reflects a flat, low learning curve.}}
\label{tab:cross-task-summary}
\footnotesize
\setlength{\tabcolsep}{3pt}
\resizebox{\linewidth}{!}{\begin{tabular}{llcccccc}
\toprule
Task & Alg. & Best switch (\% budget) & Best return & vs.\ DiCo & \rev{Speed, 50\% (M frames)} & \rev{Speed, 75\% (M frames)} & \rev{Stability (CV)} \\
\midrule
Dispersion     & MADDPG & 2.59M (21\%)  & \rev{0.0334} & \rev{tie} & \rev{6.0 / 6.8 / 7.5 / never} & \rev{7.3 / 8.1 / 9.6 / never} & \rev{0.27 / 0.20 / 0.27 / 0.02} \\
Navigation     & IPPO   & 60K (0.5\%)   & 0.0303 & $+$\rev{115}\% & \rev{1.0 / never / 1.1 / never} & \rev{1.5 / never / 1.7 / never} & \rev{0.00 / 0.52 / 0.00 / 0.01} \\
Predator-prey  & IPPO   & \rev{10.38M (86.5\%)} & \rev{1.0986} & $+$\rev{72}\% & \rev{4.6 / 10.6 / 6.9 / 4.7} & \rev{7.7 / never / never / 7.9} & \rev{0.08 / 0.59 / 0.22 / 0.13} \\
\bottomrule
\end{tabular}}
\end{table}

The best amount of sharing thus varies widely across tasks and tracks how much of the optimal behavior agents can share. When each agent has its own goal from the outset (navigation), switching almost immediately is best; when agents must first learn common behavior before breaking symmetry over shared targets (dispersion), a substantial shared phase pays off; and when agents solve a symmetric problem with identical roles (predator-prey), \rev{sharing for most of training and splitting late} is best. No single default switch point fits all three tasks: the best switch points found span two orders of magnitude in frames (60K to \rev{10.38M}), yet eight training runs per task were enough to find one that \rev{matches or improves on} DiCo on every task.


%% file: figure_dispersion_bo.tex
%
\begin{figure}[t]
    \centering
    \includegraphics[width=0.7\linewidth]{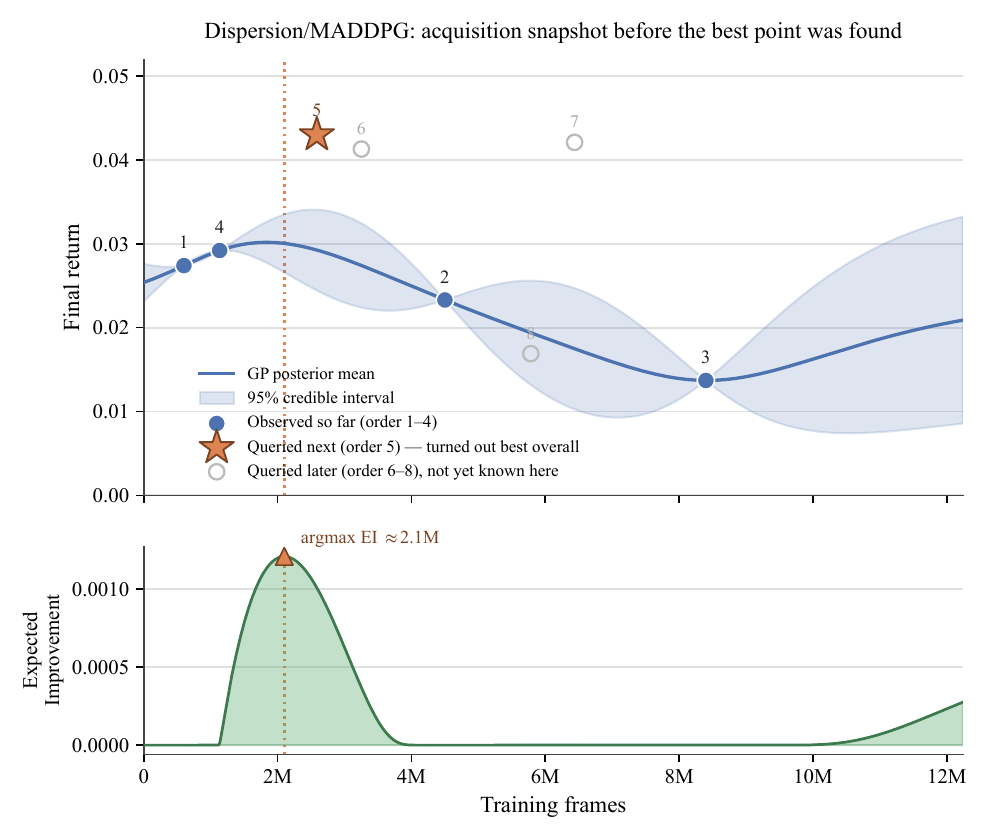}
    \caption{Dispersion (MADDPG): BOSS's GP surrogate (Mat\'ern-5/2 kernel)
    after the first four evaluations (solid circles). The bottom panel shows
    the resulting Expected Improvement, which peaks near 2{,}586{,}000 frames,
    the point BOSS queried next (star) and the best switch point found. Points
    6--8 (hollow circles), queried later, are shown for context only.}
    \label{fig:dispersion_bo_gp}
\end{figure}

%% file: conclusion.tex
\section{\rev{Limitations and Future Work}}
\label{sec:limitations}

\rev{\textbf{Scope of the evidence.} Our experiments cover three small-scale
VMAS tasks with two algorithms, IPPO and MADDPG. They show that the duration of
shared training matters and that the best duration varies with task structure,
but they do not establish that temporal parameter sharing remains beneficial
with larger teams or more demanding coordination requirements. We therefore
restrict our claims to the settings evaluated here. Evaluating BOSS on SMAC
\citep{samvelyan2019starcraft} and SMACv2 \citep{ellis2023smacv2} is an
important next step.}

\rev{\textbf{Noise in the search.} Each query in the switch-point search uses
a single training seed, so individual observations are noisy. We therefore
re-evaluate the selected switch point and DiCo over 10 seeds on every task.
Evaluating more seeds per query would make the search more robust.}

\rev{\textbf{Cost of schedule selection.} BOSS selects the switch point by
Bayesian optimization, so every new task requires a search of eight full
training runs. Queries share the same shared-phase prefix, and our
implementation reuses the corresponding checkpoints, so the reported cost
already accounts for this reuse. The search on dispersion, our most expensive
task, takes about 29.2 GPU-hours on an NVIDIA L40S. This cost is incurred once
per task, and it is the price of obtaining the task-specific switch point that
our results show to matter.}

\rev{\textbf{Restricted switching schedule.} BOSS uses a single global switch
point: all agents move from full sharing to fully independent training at the
same frame, and the transition is irreversible. This excludes schedules in which
agents with different roles or learning speeds leave the shared policy at
different times, or in which knowledge continues to be shared after
specialization. Agent-specific switching fits our formulation directly: the
scalar switch point $s$ becomes a vector $(s_1,\dots,s_n)$, where agent $i$
leaves the shared policy at $s_i$ while the remaining agents continue to share.
The same black-box search applies, but its cost grows with the number of agents.
Group-wise switching, in which agents with similar roles share a switch point,
keeps the dimension low and is a natural extension.}

\rev{\textbf{Switching on the learning state.} The switch point is fixed by a
training clock rather than by the state of learning, so the same frame count can
correspond to different stages of learning across seeds. We choose this design
because our objective, the final return after fine-tuning
(Equation~\ref{eq:switch-objective}), is observable only at the end of training,
whereas learning-state signals such as convergence of the shared phase or
gradient conflict between agents are proxies whose relation to final
performance is not known in advance. A learning-state trigger nonetheless fits
the same formulation. For example, the agents could switch once the gradient
similarity between them falls below a threshold $c$. The search would then be
over $c$ instead of $s$, and it would remain one-dimensional. Investigating such triggers is a promising
direction for future work.}

\section{Conclusions}
\label{sec:conclusion}
We proposed temporal parameter sharing, which treats the homogeneity--heterogeneity trade-off in MARL as a question of \emph{when} agents stop sharing parameters rather than \emph{whether} they share them. We formalized the resulting two-phase training as a bilevel optimization problem and introduced BOSS, which searches over the switch point with Bayesian optimization. Across three VMAS tasks, BOSS \rev{matches or exceeds} DiCo on every task without any architectural change, and the best amount of sharing ranges from almost none (navigation) to a substantial shared phase (dispersion) to \rev{sharing for most of training (predator-prey)}, reflecting how much of each task's optimal behavior is shared across agents.

%% file: ai_use_statement.tex
%

\subsection*{AI Use Statement}

In this work, we used generative AI tools (Claude, Anthropic) for drafting and
revising prose throughout the paper, for readability and copy-editing, for
finding and formatting references, and for drawing the overview schematic
(Figure~\ref{fig:overview}). We also used generative AI to help refine the
presentation of the method: it suggested revisions to the formal statement of
the bilevel problem (in particular, defining the lower-level solution as the
output of the training procedure, Definition~\ref{def:bilevel}) and to the
argument for why gradient-based bilevel methods do not apply, and it drafted
parts of the text that interpret our experimental results. In addition, we
used generative AI for minor assistance with experiment code, such as plotting
scripts and small implementation snippets. The research idea, the two-phase
training method, the use of Bayesian optimization, the experimental design,
and all experiments are the authors' own work. We have reviewed all
AI-assisted work: we checked every AI-suggested mathematical statement and
equation, verified all AI-drafted interpretations against our experimental
results, checked all AI-suggested references against their original sources,
and re-ran and tested any code that generative AI touched. We take
responsibility for the final content of this paper, including all text,
claims, and artifacts produced with the aid of generative AI.

%% file: appendix.tex
%
\section{Appendix}
\subsection{BOSS Algorithm}
\label{sec:appendix-alg}

Algorithm~\ref{alg:bo} gives the complete BOSS procedure described in Section~\ref{sec:bo}.

\begin{algorithm}[h]
\caption{BOSS: Bayesian optimization of the switch point with two-phase training (Definition~\ref{def:bilevel}).}
\label{alg:bo}
\begin{algorithmic}[1]
\Function{TwoPhaseTrain}{$s$}
    \State $\thetahom \gets \boldsymbol{\theta}_0 \in \Thetahom$ \Comment{random shared initialization}
    \While{frames collected $< s$} \Comment{shared phase: $\mathcal{A}_{\mathrm{sh}}(\boldsymbol{\theta}_0; s)$}
        \State $\thetahom \gets$ RL update with parameters shared across agents \Comment{IPPO / MADDPG}
    \EndWhile
    \State $\theta^i_{\mathrm{HET}} \gets \thetahom$ for all $i \in \mathcal{N}$ \Comment{switch: untie parameters}
    \While{frames collected $< S_{\max} - s$} \Comment{lower level: $\mathcal{A}_{\mathrm{ind}}$, Eq.~\ref{eq:lower-level-formal}}
        \For{$i \in \mathcal{N}$}
            \State $\theta^i_{\mathrm{HET}} \gets \operatorname{RL\text{-}update}\big(\theta^i_{\mathrm{HET}};\, \ell_i(\theta^i_{\mathrm{HET}}; \thetahet^{-i})\big)$
        \EndFor
    \EndWhile
    \State \Return $y = L_U(\thetahet)$ \Comment{Equation~\ref{eq:def-LU}}
\EndFunction
\Statex
\Require Budget of $N_0$ random initial points and $T$ EI-guided queries
\Ensure Best switch point $s^*$
\State $\mathcal{D} \gets \{(s_j, \Call{TwoPhaseTrain}{s_j})\}_{j=1}^{N_0}$ with $s_j$ drawn at random from $[0, S_{\max}]$
\For{$t = 1, \ldots, T$}
    \State Fit the GP posterior $f \mid \mathcal{D}$ (Equation~\ref{eq:gp-prior})
    \State $s' \gets \arg\max_{s \,\in\, [0,\, S_{\max}]} \mathrm{EI}(s)$ \Comment{Equation~\ref{eq:ei-argmax}}
    \State $\mathcal{D} \gets \mathcal{D} \cup \{(s', \Call{TwoPhaseTrain}{s'})\}$
\EndFor
\State \Return $s^* \gets \arg\min_{(s_j,\, y_j)\, \in\, \mathcal{D}} y_j$
\end{algorithmic}
\end{algorithm}

\subsection{Tasks and Experimental Setup}
\label{sec:appendix-tasks}

\begin{figure}[h]
    \centering
    \begin{subfigure}[b]{0.24\linewidth}
        \centering
        \includegraphics[width=\linewidth]{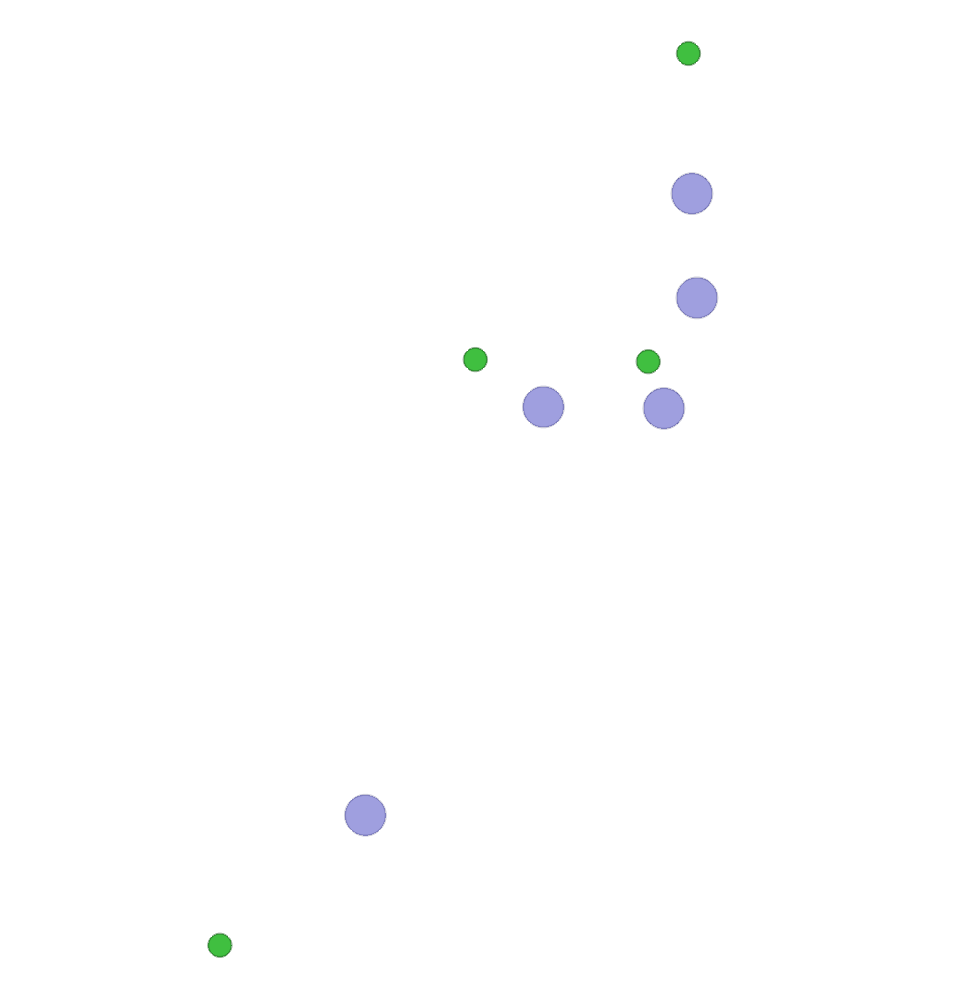}
        \caption{Dispersion}
    \end{subfigure}
    \hfill
    \begin{subfigure}[b]{0.24\linewidth}
        \centering
        \includegraphics[width=\linewidth]{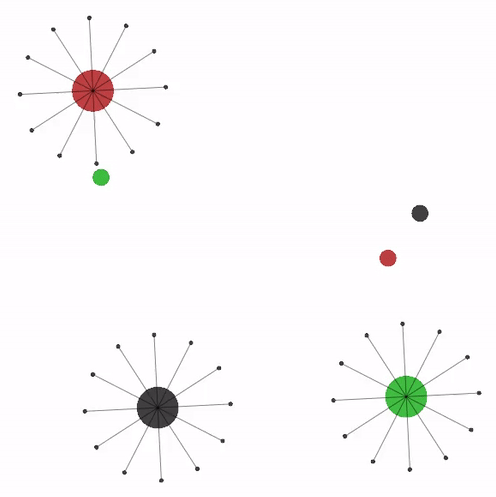}
        \caption{Navigation}
    \end{subfigure}
    \hfill
    \begin{subfigure}[b]{0.24\linewidth}
        \centering
        \includegraphics[width=\linewidth]{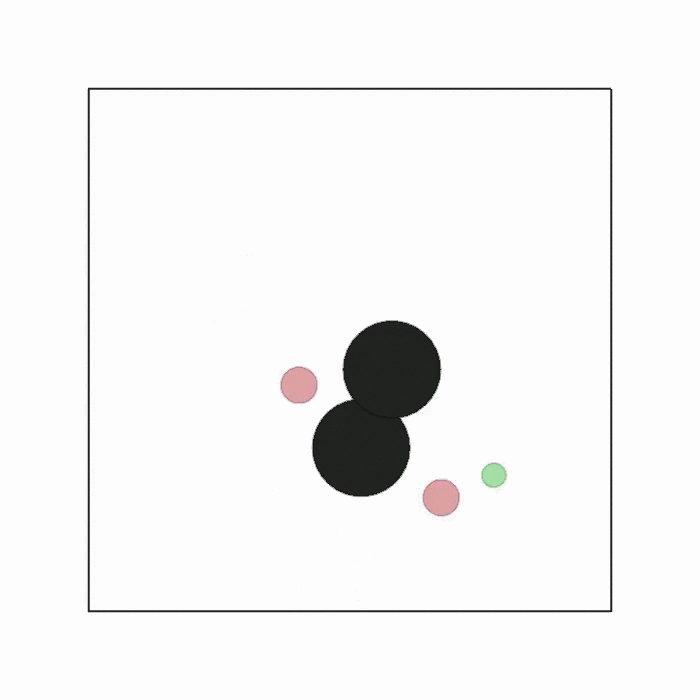}
        \caption{Predator-prey}
    \end{subfigure}
    \hfill
    \caption{The \rev{three} VMAS tasks used in this paper. Renders are taken from the simulator's scenario previews~\citep{bettini2022vmas}.}
    \label{fig:vmas-tasks}
\end{figure}

Figure~\ref{fig:vmas-tasks} shows the \rev{three} VMAS~\citep{bettini2022vmas} tasks used in this paper: dispersion, navigation, and predator-prey in Section~\ref{sec:experiments}. The renders are taken from the simulator's scenario previews. In dispersion, green discs are agents and purple discs are the food particles they must spread out to collect. In navigation, each colored disc is an agent and the small disc of matching color is its goal; the radiating lines are each agent's range sensor. In predator-prey, the red discs are the two predators, the green disc is the prey, and the black discs are static obstacles. All experiments use TorchRL~\citep{bou2023torchrl} and BenchMARL~\citep{bettini2024benchmarl} and were run on NVIDIA A40 and L40S GPUs.

\textbf{Hyperparameters.} For IPPO and MADDPG we use BenchMARL's default algorithm and model configurations, including network architectures, optimizer settings, and training hyperparameters, without task-specific tuning. The same configuration is used in both the shared and the independent phase of BOSS and for the FuPS and NoPS controls; the only quantities that differ across runs are the total frame budget $S_{\max}$ of each task (given in Section~\ref{sec:experiments} and Appendix~\ref{sec:exp-tag}) and, for BOSS, the switch point $s$. DiCo uses the same defaults with the per-task diversity target \texttt{desired\_snd} from \citet{bettini2024controlling}.

\subsection{Predator-Prey: A Late Switch}
\label{sec:exp-tag}

In predator-prey, two cooperating predators (the adversary group) chase a single prey in a near-zero-sum pursuit task, and both groups are trained with IPPO. Unlike the other tasks, the environment has two asymmetric agent groups; only the predator group can be split, since the prey group has a single member. \rev{All methods train the predators against a prey that is frozen after 3{,}000{,}000 frames, following the DiCo baseline, so the comparison is made under identical conditions.}

\begin{figure}[h]
    \centering
    \includegraphics[width=0.7\linewidth]{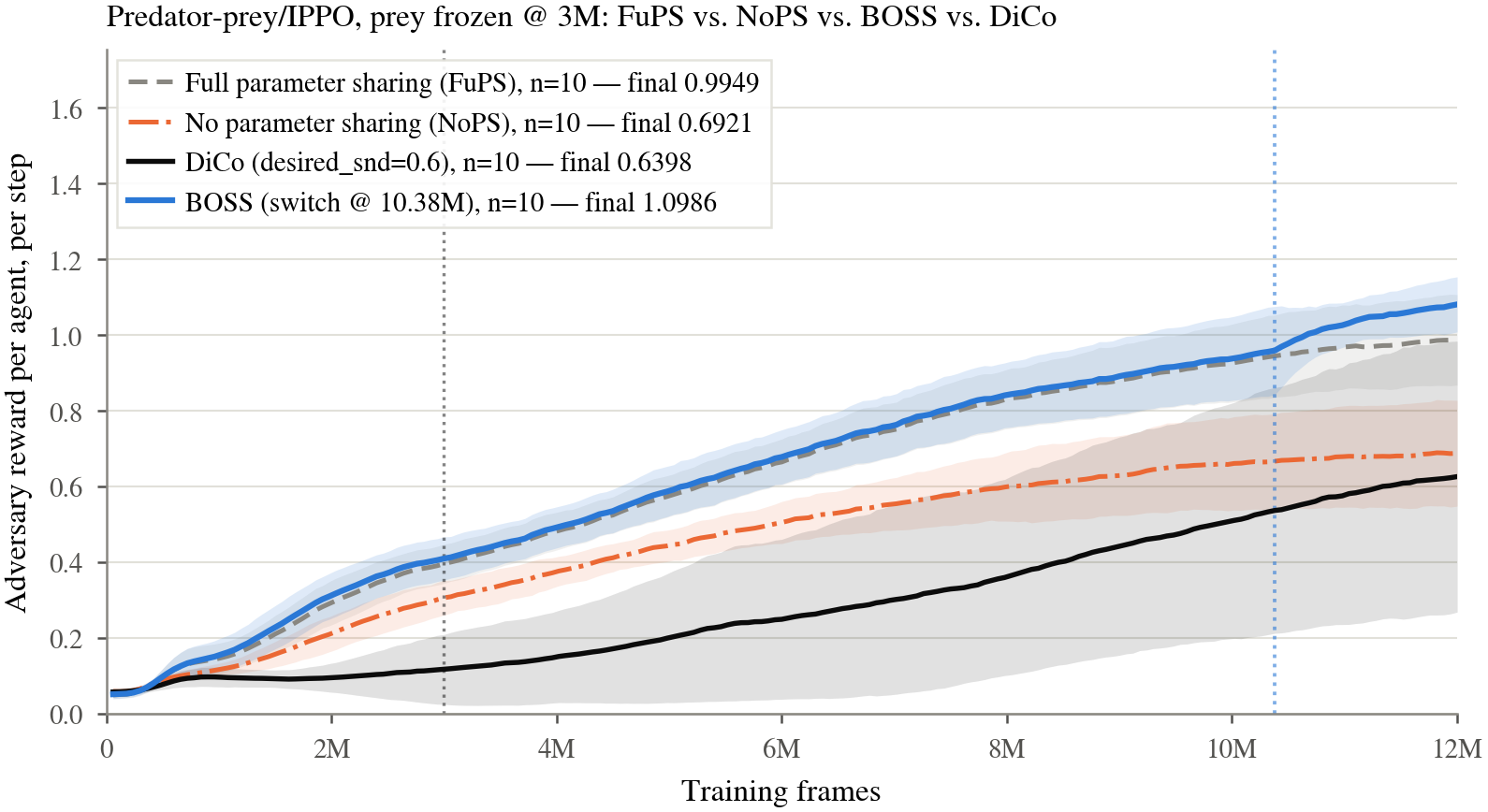}
    \caption{\rev{Predator-prey (IPPO): predator reward per agent, per step, vs.\ training frames over a 12{,}000{,}000-frame budget, with the prey frozen after 3{,}000{,}000 frames (dotted gray line) for all methods. FuPS (dashed gray, final 0.9949), NoPS (dash-dot orange, final 0.6921), DiCo (\texttt{desired\_snd=0.6}, solid black, final 0.6398), and BOSS (solid blue, switch at 10{,}380{,}000 frames, marked by the dotted blue line, final 1.0986). All methods are averaged over 10 training seeds, with shaded bands showing $\pm 1$ std. All curves are EMA-smoothed ($\alpha=0.9$) for readability.}}
    \label{fig:tag-bo-results}
\end{figure}

We compare full sharing of the predator policy for the entire 12{,}000{,}000-frame budget (FuPS), \rev{no sharing (NoPS)}, DiCo (\texttt{desired\_snd=0.6}), and the BOSS search over the switch point, which optimizes the predators' reward averaged over the last five training iterations. Table~\ref{tab:tag_bo} lists the eight switch points the search evaluated, in the order they were queried: the first three are the random initial design and the remaining five are GP~+~Expected Improvement proposals (Section~\ref{sec:bo}). Figure~\ref{fig:tag-bo-results} compares FuPS, \rev{NoPS,} DiCo, and the best switch point found.

\input{table_tag_bo}

\rev{Full sharing is a strong policy here, reaching 0.9949 over 10 seeds, well above NoPS (0.6921) and DiCo (0.6398): unlike in navigation and dispersion, the two predators face a symmetric sub-problem (chasing the same prey), so there is little need for them to specialize, and a shared policy learns from both predators' experience, which is especially valuable early, while the prey is still changing. In the search (Table~\ref{tab:tag_bo}), the point that shares least (0.5\% of the budget) scores by far the worst (0.656), because splitting almost immediately leaves each predator to learn from only its own experience, as in NoPS; from about 64\% of the budget onward, returns lie in a plateau of 1.25--1.32 with a best of 1.315 at 10.38M frames (single seed). The best BOSS switch point, 10.38M frames (86.5\% of the budget), nonetheless improves on full sharing, reaching 1.0986 (10\% higher, 72\% above DiCo). Its curve tracks FuPS closely until the switch and pulls ahead afterward. After the prey is frozen (3M frames) the task is easier, but pooled experience still speeds up learning, so the benefit of sharing persists well past the freeze; behavioral diversity pays off only once the shared policy has largely converged, which is why a long shared phase followed by a late split is best.}

\subsection{Extended Discussion}
\label{sec:appendix-discussion}

This subsection expands on the summary in Section~\ref{sec:exp-synthesis}.

\textbf{\rev{Dispersion search.}} \rev{Table~\ref{tab:dispersion_bo} lists the eight switch points the dispersion search evaluated, in the same format as Table~\ref{tab:tag_bo}. Returns peak at 0.0430 for a switch at 2.586M frames (21.1\% of the budget) and remain high at 3.252M (0.0413), but are lower for earlier switches (0.0274 at 4.9\%, 0.0292 at 9.3\%) and for most later ones (0.0233 at 36.8\%, 0.0169 at 47.3\%, 0.0137 at 68.6\%). The landscape is not unimodal: 6.438M (52.6\%) reaches 0.0421, between two much lower points, which reflects the noise of single-seed evaluations.}

\input{table_dispersion_bo}

\textbf{Navigation search and learning dynamics.} Table~\ref{tab:navigation_bo} lists the eight switch points the navigation search evaluated, in the same format as Table~\ref{tab:tag_bo}.

\input{table_navigation_bo}

\rev{The search is decisive: every switch point at or below 4\% of the budget reaches 0.030--0.0305, while every point at 10\% or more drops to 0.007--0.022. Over 10 seeds (Figure~\ref{fig:navigation-bo-results}; the BOSS runs exclude the seed used in the search), the best point, which shares for just 0.5\% of the budget (60{,}000 frames), reaches 0.0303, nearly identical to NoPS (0.0302), about twice DiCo at \texttt{desired\_snd=1.2} (0.0141), and more than $5\times$ FuPS (0.0054).}

\rev{The learning curves differ more than the final values do. Full sharing
plateaus at about 0.005 by roughly 2M frames: with distinct per-agent goals,
a single shared policy cannot specialize. NoPS, whose agents start from
independent random initializations, climbs slightly slower than BOSS and with large variation across seeds early on, and only merges with BOSS at about 6M frames. DiCo at \texttt{desired\_snd=1.2} rises to about 0.011 near 4M frames, dips to about 0.008 near 5M, then climbs again to 0.0141, with wide seed bands throughout; at \texttt{desired\_snd=3} its reward drops below zero from the start and ends at $-$0.0101, the worst of all methods. BOSS rises almost immediately after the brief shared phase and is within a few percent of its plateau by about 3--4M frames, ahead of NoPS until the two converge. Its variation across seeds is much smaller than that of NoPS and DiCo, especially early on, and its seed bands are as thin as those of FuPS, so it combines the final reward of NoPS with the stability of FuPS. A shared phase of well under 1\% of the budget thus suffices to give both agents a common starting competence, basic movement toward a goal, before they specialize, improving the speed and reliability of learning.}

\textbf{Task structure and switch points.} The fraction of the budget that each task's best switch point spends sharing spans nearly the whole range, from 0.5\% (navigation) to \rev{86.5}\% (predator-prey), and the ordering follows how symmetric each task's coordination problem is. Navigation assigns each agent its own goal from the outset, so a shared policy has little to learn before the agents must specialize, and the best switch point is essentially ``split immediately.'' Dispersion lies in between. In dispersion, agents must break symmetry over \emph{which} agent claims which particle, which benefits from a somewhat longer shared phase (about 21\%). Predator-prey lies at the opposite extreme from navigation: the two predators solve a symmetric pursuit problem with identical roles, \rev{so a shared policy learns from both predators' experience and splitting early gives up that benefit}. The switch point is accordingly the latest of the \rev{three} (\rev{86.5\%} of the budget), and \rev{a late split gives a further gain over never splitting (10\%), whereas in dispersion the best switch point exceeds never sharing by \rev{8}\%}. In short, \emph{the less individually differentiated a task's optimal behavior is, the longer the homogeneous phase should run}, a pattern that holds across all \rev{three} tasks despite their different algorithms (IPPO \rev{and} MADDPG) and reward structures.

\textbf{Search efficiency.} A fixed budget of eight training runs per task (three random, five EI-guided) was enough to find a switch point that \rev{matches or improves on} DiCo on every task, even though the best switch points differ by two orders of magnitude in frames (60K to \rev{10.38M}) and the search needed no task-specific tuning beyond the frame budget $S_{\max}$. A fixed, hand-picked sweep would \rev{be poorly suited} here: because navigation's and predator-prey's best points lie at opposite ends of $[0, S_{\max}]$, any sweep coarse enough to be affordable across tasks (e.g., three or four evenly spaced candidates) risks missing the best region on some task, whereas the GP surrogate directs its five adaptive queries toward whichever region the random initial design suggests is promising.

\textbf{Caveats.} Every point in the switch-point searches uses a single training seed, so individual $(s, y)$ observations are noisy. We re-evaluated the best switch point and DiCo \rev{over 10 seeds for dispersion (Figure~\ref{fig:dispersion-bo-results}), navigation (Figure~\ref{fig:navigation-bo-results}), and predator-prey (Figure~\ref{fig:tag-bo-results})}. For navigation and dispersion, the reruns confirmed the search's conclusions: the best region of navigation's landscape is separated from the rest by a margin much larger than the run-to-run noise, and in dispersion BOSS \rev{reaches reward on par with DiCo over 10 seeds}.

%
%
%
%
%

\subsection{\rev{Behavioral Diversity of BOSS}}
\label{sec:appendix-snd}

\begin{figure}[h]
    \centering
    \includegraphics[width=\linewidth]{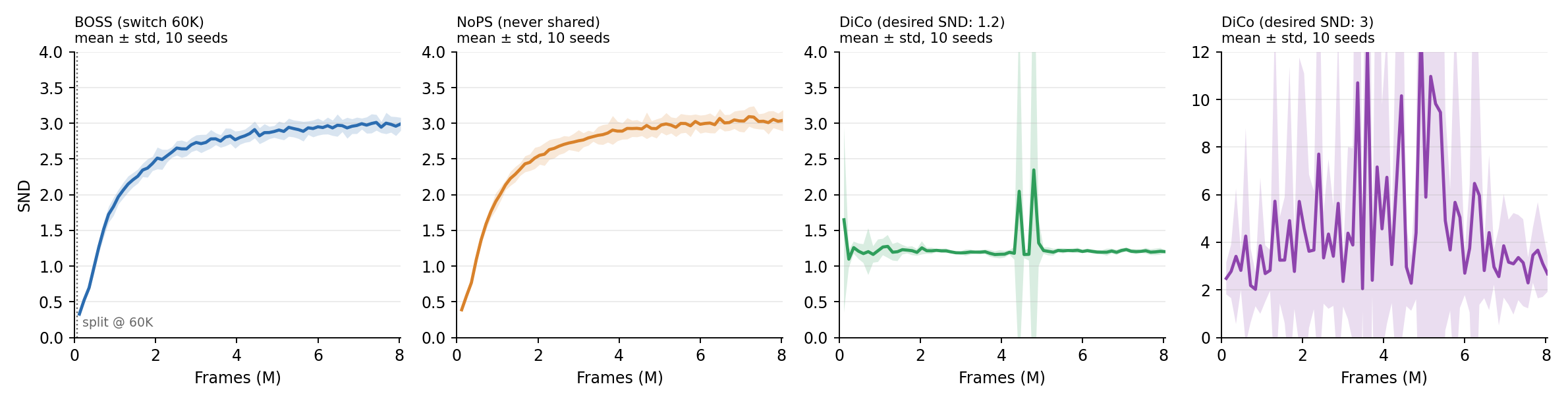}
    \caption{\rev{SND over training on Navigation (IPPO), mean $\pm$ 1 std over 10 seeds. Panels, left to right: BOSS (blue; the dotted vertical line marks the switch at 60{,}000 frames), NoPS (orange), DiCo with \texttt{desired\_snd=1.2} (green), and DiCo with \texttt{desired\_snd=3} (purple). The y-axis of the rightmost panel has a larger range than the other three.}}
    \label{fig:navigation-snd}
\end{figure}

\rev{BOSS is motivated by the premise that agents should first learn shared behavior and then diverge into distinct policies. The reward curves in the main text are consistent with this premise but do not measure divergence itself. Here we quantify it directly on Navigation (IPPO), using 10 random seeds per method as Figure~\ref{fig:navigation-bo-results}.}

\textbf{\rev{Metric.}} \rev{We measure behavioral diversity with System Neural Diversity (SND; \citealt{bettini2025system}), the quantity that DiCo~\citep{bettini2024controlling} constrains. For $n$ agents with policies $\pi_1,\dots,\pi_n$,
\begin{equation}
\mathrm{SND}(\pi_1,\dots,\pi_n) = \frac{2}{n(n-1)} \sum_{i=1}^{n} \sum_{j=i+1}^{n} \mathbb{E}_{o}\!\left[ W_2\big(\pi_i(\cdot\mid o),\, \pi_j(\cdot\mid o)\big) \right],
\label{eq:snd}
\end{equation}
where $\pi_i(\cdot\mid o)$ is agent $i$'s action distribution given an observation $o$, $W_2(\cdot,\cdot)$ is the 2-Wasserstein distance between two such distributions, and the expectation is taken over observations $o$. Equation~\ref{eq:snd} is the mean pairwise Wasserstein distance between agents' action distributions. SND is zero if and only if all agents act identically, and it grows as their policies diverge. We omit FuPS, whose SND is zero by construction because all agents share one policy.}

\textbf{\rev{BOSS develops diverse policies after the switch.}} \rev{Up to the switch, BOSS's agents share all parameters, so their SND is zero by construction. After the switch, SND rises from about 0.3 at the first logged point to about 2.0 within 1M frames and levels off at about 3 by 4--5M frames (Figure~\ref{fig:navigation-snd}, left). The seed bands are narrow, so this divergence is consistent across all 10 seeds. NoPS, whose agents are independent from the start, follows a similar trajectory and also ends at an SND of about 3, so a brief shared phase does not reduce the diversity that BOSS's agents ultimately reach. The rise in SND coincides with the rise in BOSS's reward (Figure~\ref{fig:navigation-bo-results}), consistent with the performance gains arising from agent specialization.}

\textbf{\rev{DiCo with a higher target SND.}} \rev{With a target of 1.2, DiCo holds its SND close to the target throughout, apart from two brief spikes near 4.4M and 4.8M frames (Figure~\ref{fig:navigation-snd}, third panel). Since BOSS and NoPS both end up with an SND value of 3.0, DiCo's lower reward could stem from its smaller target. To test this, we also ran DiCo with \texttt{desired\_snd=3}. Training is unstable under this setting: SND oscillates between about 2 and 12 with wide seed bands and never settles at the target (Figure~\ref{fig:navigation-snd}, right), and the final reward is negative ($-$0.0101; Figure~\ref{fig:navigation-bo-results}). Raising DiCo's target therefore does not close the gap to BOSS, which reaches a comparable level of diversity stably and without controlling SND during training.}

\subsection{\rev{Bayesian Optimization versus Grid and Random Search}}
\label{sec:appendix-bo-vs-grid}

\begin{figure}[h]
    \centering
    \includegraphics[width=\linewidth]{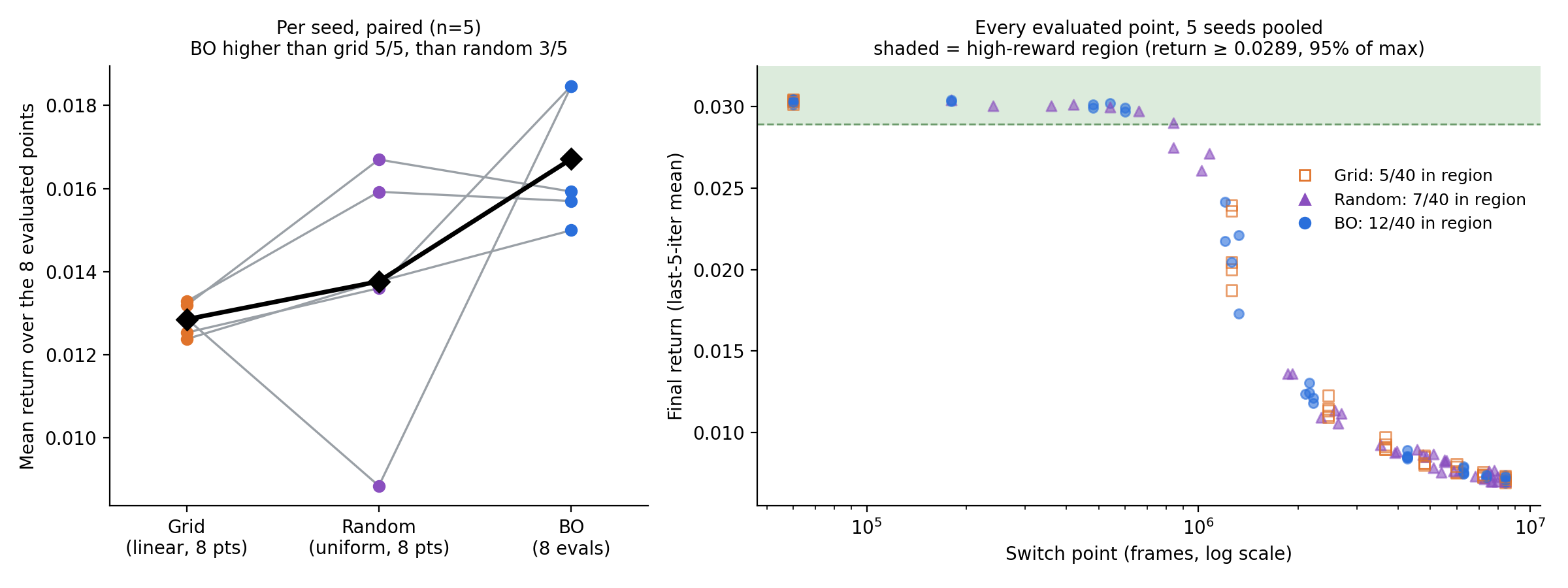}
    \caption{\rev{BO versus grid and random search on Navigation (IPPO), each with 8 training runs per search and 5 seeds. \textbf{Left:} mean final return over the 8 evaluated points of each search, paired by seed (thin gray lines); black diamonds are means over seeds. BO is higher than grid search on 5/5 seeds and higher than random search on 3/5. \textbf{Right:} every evaluated point, pooled over the 5 seeds, against the switch point (log scale). The shaded band is the high-reward region (return $\geq 0.0289$, 95\% of the maximum); the legend gives how many of each method's 40 points fall inside it. Final return is the mean over the last 5 training iterations.}}
    \label{fig:navigation-bo-vs-grid}
\end{figure}

\rev{The strength of Bayesian optimization (BO) is that it adapts its search to the task: it concentrates queries where the return is high while still exploring unseen regions. This matters because the best switch point varies widely across tasks, from 0.5\% of the budget in navigation to 21\% in dispersion and 86.5\% in predator-prey (Table~\ref{tab:cross-task-summary}). A grid is rigid: it fixes its resolution in advance, whatever the task. A linear grid of 8 points over our search range is spaced by about $1.2\times10^{6}$ frames, wider than Navigation's entire high-reward region, so it can place at most one point there. Random search is not tied to a fixed resolution but is unreliable, because how many points land in the good region is left to chance. To test whether BO is beneficial, we compare it against both under the same budget of eight training runs per search: \emph{grid search} (eight linearly spaced switch points over the search range) and \emph{random search} (eight points drawn uniformly over the range). We use Navigation (IPPO), where the high-reward region lies at the start of the range, with 5 seeds per method, so each method evaluates 40 switch points in total. BO and grid search share the two endpoints of the range.}

\textbf{\rev{BO adapts its queries to the task.}} \rev{We report the mean final return over a search's 8 evaluated points, which measures how well a search spends its budget (Figure~\ref{fig:navigation-bo-vs-grid}, left), and the number of evaluated points that fall in the high-reward region (right). BO is higher on both. Its mean return over the evaluated points is about 0.017, against about 0.013 for grid search and about 0.014 for random search, and 12 of its 40 points lie in the high-reward region, against 5 for grid search and 7 for random search.}

\textbf{\rev{Grid search is rigid.}} \rev{A linear grid spreads its 8 points uniformly over the range whatever the task, so on Navigation only its first point, the start of the range, falls in the high-reward region (5 of 40 across seeds). It finds the best switch point here only because that point happens to sit at the start of the range. Had the optimum been elsewhere, as in dispersion or predator-prey, a grid of this resolution could easily miss it, whereas BO does not rely on where the optimum lies.}

\textbf{\rev{Random search is unreliable.}} \rev{The random-search results in Figure~\ref{fig:navigation-bo-vs-grid} are a single realization of a random procedure, so they show one possible outcome rather than its typical behavior. To evaluate the procedure itself, we provide a back-of-the-envelope calculation. The high-reward region spans roughly the first $8.4\times10^{5}$ frames of the search range $[6\times10^{4},\, 8.4\times10^{6}]$, so a uniform draw lands in it with probability $p \approx 0.1$. With $k$ draws, the number of hits is Binomial$(k, p)$. For one search ($k=8$), the expected number of hits is $kp \approx 0.8$ and the probability of no hit is $(1-p)^{8} \approx 0.43$: random search would miss the region entirely in about 4 of 10 searches. Over the 40 points of 5 seeds, the expected number of hits is 4 with standard deviation $\sqrt{kp(1-p)} \approx 1.9$. The 7 hits observed are therefore within the range expected by chance ($P(X\geq 7)\approx 0.10$), and a different draw could give noticeably different results, whereas BO's 12 is well above the expectation.}

\subsection{\rev{Predator-Prey Against a Common Frozen Prey}}
\label{sec:appendix-commonprey}

\begin{figure}[h]
    \centering
    \includegraphics[width=0.7\linewidth]{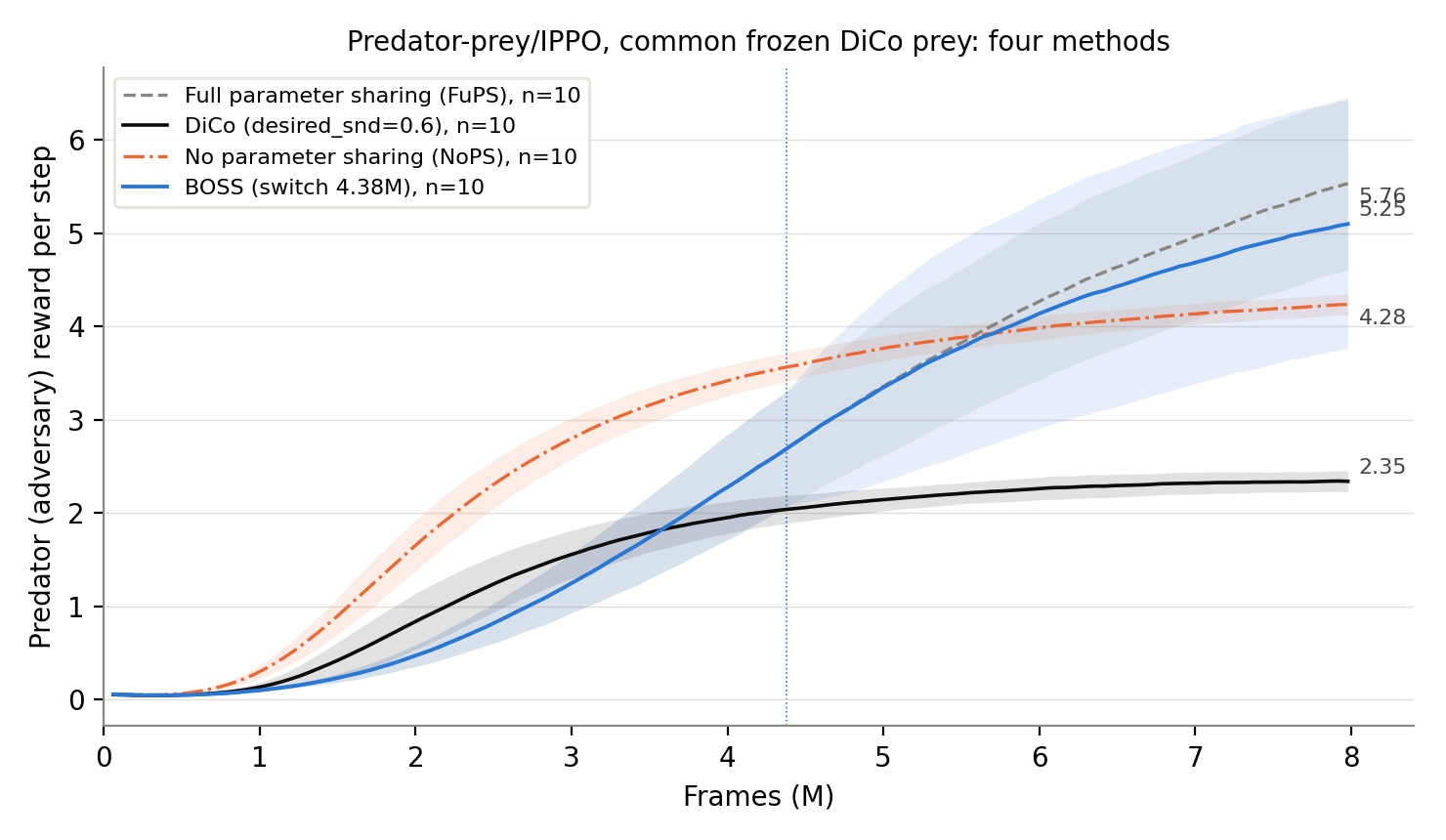}
    \includegraphics[width=0.7\linewidth]{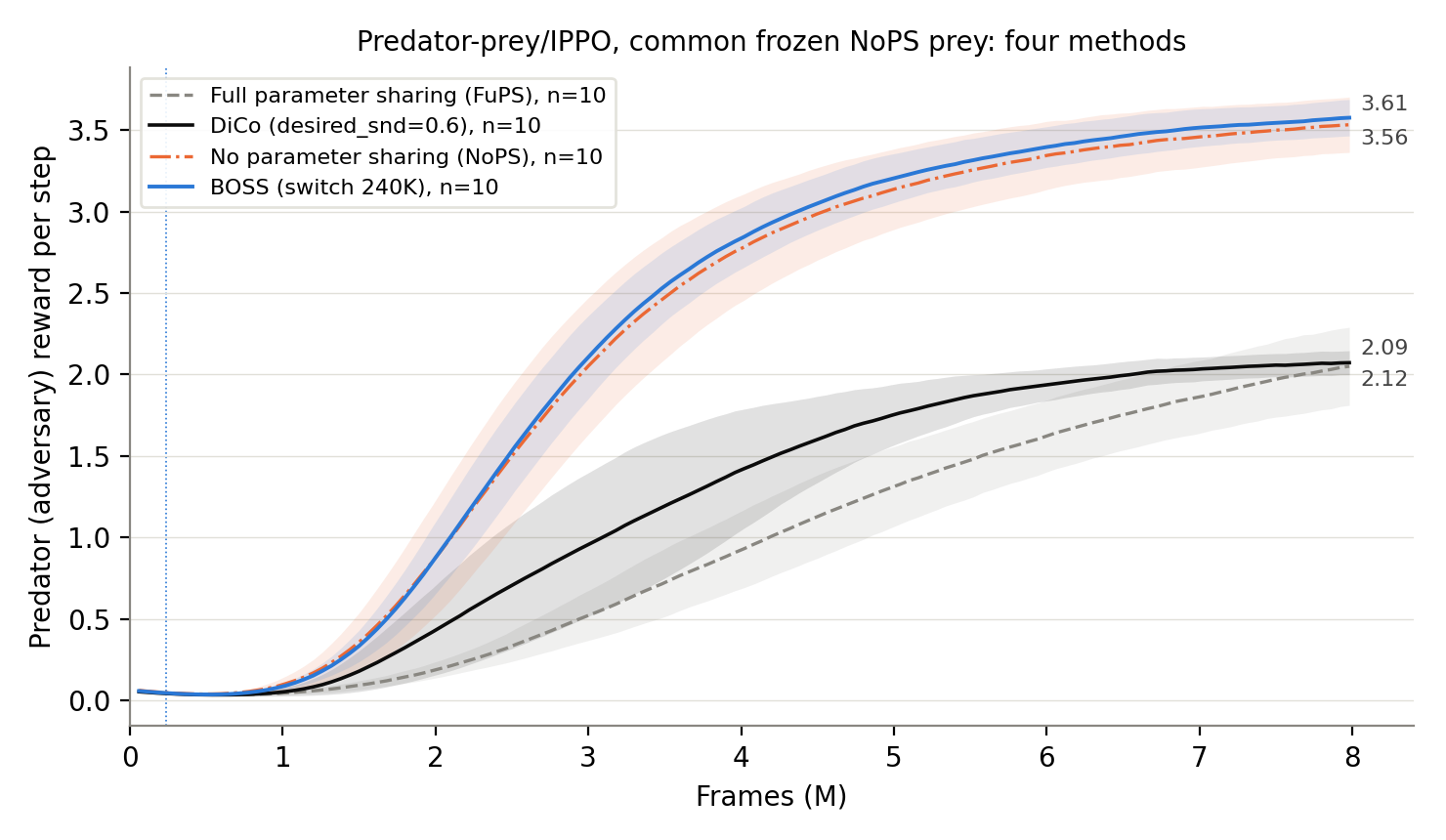}
    \caption{\rev{Predator-prey (IPPO) against a common frozen prey: predator reward per agent, per step, vs.\ training frames over 8{,}000{,}000 frames. \textbf{Top:} the prey is taken from a DiCo run. \textbf{Bottom:} the prey is taken from a NoPS run. In both panels, FuPS (dashed gray), DiCo (\texttt{desired\_snd=0.6}, solid black), NoPS (dash-dot orange), and BOSS (solid blue; the dotted blue line marks the switch, at 4{,}380{,}000 frames in the top panel and 240{,}000 frames in the bottom panel) face the same prey, which is frozen from the start of training. Curves are the mean over 10 seeds, with shaded bands showing $\pm 1$ std and EMA smoothing ($\alpha=0.9$). The number at the right end of each curve is the mean reward over the last 5 training iterations.}}
    \label{fig:tag-commonprey}
\end{figure}

\rev{In the main predator-prey experiment (Section~\ref{sec:exp-tag}), each run trains its own prey for the first 3M frames, so the opponent the predators face differs between runs and methods. Here we remove that difference: every method trains its predators against one and the same frozen prey, so any gap in reward comes only from how the predators share parameters. We use two such preys, one taken from a DiCo run and one from a NoPS run. Each prey is trained for 3M frames in that run and then frozen, and all methods train their predators against the frozen prey from the first frame. We use 10 seeds per method and an 8M-frame horizon (Figure~\ref{fig:tag-commonprey}). As in the main experiment, BOSS shares parameters up to the switch point and runs the same split afterward.}

\textbf{\rev{DiCo prey.}} \rev{BOSS ends at 5.25, which is 123\% above DiCo (2.35) and 23\% above NoPS (4.28), and 9\% below FuPS (5.76). The ordering over training differs across methods. NoPS learns fastest early and leads until about 5.5M frames, then flattens out and is overtaken by BOSS and FuPS. BOSS tracks FuPS until its switch at 4.38M frames, because the two share parameters until then, and ends slightly below it. The seed bands of BOSS and FuPS overlap almost entirely, so with 10 seeds we cannot separate them. Both clearly exceed DiCo, whose reward plateaus at about 2.3.}

\textbf{\rev{NoPS prey.}} \rev{With the switch at 240K frames, BOSS and NoPS are nearly indistinguishable throughout training and end at 3.61 and 3.56 (a 1\% difference), well within the seed bands. Both are about 70\% above DiCo (2.09) and FuPS (2.12), which learn more slowly and reach a lower level. Sharing all parameters for the whole budget is therefore a poor choice against this prey, and the short shared phase of BOSS neither helps nor hurts compared with training independently from the start.}

\textbf{\rev{Takeaway.}} \rev{Against both preys, BOSS is well above DiCo,
which is consistent with the main experiment
(Table~\ref{tab:cross-task-summary}). The switch points also differ widely
(4.38M vs.\ 240K frames), and so does the ranking of FuPS and NoPS: FuPS is
best against the DiCo prey and among the worst against the NoPS prey, while
NoPS shows the opposite pattern. The best amount of sharing thus depends on the
opponent as well as on the task, and BOSS, with its switch point chosen per
setting, is competitive with the better of the two naive controls in each case:
it is within 9\% of FuPS against the DiCo prey and ties NoPS against the NoPS
prey. We note that these results cover only two frozen preys, in future work,
we will explore more kinds of preys.}

%% file: table_tag_bo.tex
\begin{table}[htbp]
    \centering
    \caption{\rev{BO query order on predator-prey (IPPO, prey frozen after 3M frames). Range $[60\text{K}, 10.8\text{M}]$ frames, 12M-frame budget, seed 0. Return is the adversary per-agent, per-step reward averaged over the last 5 training iterations. The best point is in bold.}}
    \label{tab:tag_bo}
    \rev{\begin{tabular}{rlrr}
        \toprule
        Query & Phase & Switch point (frames) & Return \\
        \midrule
        1 & initial & 60{,}000     & 0.656 \\
        2 & initial & 5{,}460{,}000  & 1.180 \\
        3 & initial & 10{,}800{,}000 & 1.287 \\
        4 & EI      & \textbf{10{,}380{,}000} & \textbf{1.315} \\
        5 & EI      & 8{,}520{,}000  & 1.279 \\
        6 & EI      & 9{,}780{,}000  & 1.259 \\
        7 & EI      & 10{,}680{,}000 & 1.271 \\
        8 & EI      & 7{,}680{,}000  & 1.253 \\
        \bottomrule
    \end{tabular}}
\end{table}

%% file: table_dispersion_bo.tex
\begin{table}[htbp]
    \centering
    \caption{\rev{BO query order on dispersion (MADDPG). Range $[600\text{K}, 8.4\text{M}]$ frames, 12.24M-frame budget, seed 0. Return is the per-step reward averaged over the last 5 training iterations. The best point is in bold.}}
    \label{tab:dispersion_bo}
    \rev{\begin{tabular}{rlrr}
        \toprule
        Query & Phase & Switch point (frames) & Return \\
        \midrule
        1 & initial & 600{,}000   & 0.0274 \\
        2 & initial & 4{,}500{,}000 & 0.0233 \\
        3 & initial & 8{,}400{,}000 & 0.0137 \\
        4 & EI      & 1{,}134{,}000 & 0.0292 \\
        5 & EI      & \textbf{2{,}586{,}000} & \textbf{0.0430} \\
        6 & EI      & 3{,}252{,}000 & 0.0413 \\
        7 & EI      & 6{,}438{,}000 & 0.0421 \\
        8 & EI      & 5{,}784{,}000 & 0.0169 \\
        \bottomrule
    \end{tabular}}
\end{table}

%% file: table_navigation_bo.tex
\begin{table}[htbp]
    \centering
    \caption{\rev{BO query order on navigation (IPPO). Range $[60\text{K}, 8.4\text{M}]$ frames, 12M-frame budget, seed 0. Return is the per-step reward averaged over the last 5 training iterations. The best point is in bold.}}
    \label{tab:navigation_bo}
    \rev{\begin{tabular}{rlrr}
        \toprule
        Query & Phase & Switch point (frames) & Return \\
        \midrule
        1 & initial & \textbf{60{,}000}  & \textbf{0.0304} \\
        2 & initial & 4{,}260{,}000 & 0.0084 \\
        3 & initial & 8{,}400{,}000 & 0.0069 \\
        4 & EI      & 480{,}000     & 0.0301 \\
        5 & EI      & 2{,}100{,}000 & 0.0124 \\
        6 & EI      & 6{,}300{,}000 & 0.0075 \\
        7 & EI      & 1{,}200{,}000 & 0.0217 \\
        8 & EI      & 180{,}000     & 0.0303 \\
        \bottomrule
    \end{tabular}}
\end{table}